\documentclass[aps,pra,reprint,superscriptaddress,nofootinbib,nobibnotes,floatfix]{revtex4-2}
\usepackage{amsmath,amssymb,bm,graphicx,xcolor}
\usepackage[colorlinks=true,linkcolor=blue,citecolor=blue,urlcolor=blue]{hyperref}
\graphicspath{{figs/}}
\newcommand{\ket}[1]{|#1\rangle}
\newcommand{\bra}[1]{\langle #1|}
\newcommand{\Neel}{\text{N\'eel}}

\begin{document}

\title{Many-body magic and the non-Hermitian skin effect in Hatano-Nelson chains}

\author{D. C. Liu}
\email{dongchang.liu@anu.edu.au}
\author{Hui Li}
\author{Murray T. Batchelor}
\email{murray.batchelor@anu.edu.au}
\affiliation{Mathematical Sciences Institute, Australian National University, Canberra ACT 2601, Australia}
\date{\today}

\begin{abstract}
The non-Hermitian skin effect can coexist with extensive many-body nonstabilizerness, or magic. We derive an upper bound on pure-state stabilizer R\'enyi entropy in terms of on-site number fluctuations. Extensive magic requires these fluctuations to persist over a finite fraction of the system. In the half-filled Hatano-Nelson chain, edge accumulation forces the magic density to vanish if it leaves almost every site nearly empty or nearly full. For the clean open chain, we relate the bound to the emptiness formation probability in the corresponding Hermitian state. We prove that typical many-body eigenstates have subextensive magic at any fixed nonzero uniform hopping asymmetry. At moderate asymmetry the ground state retains fluctuations throughout the bulk, and our numerical results support extensive magic. After a N\'eel quench, we find numerical evidence for a disorder-driven transition from subextensive to extensive magic. The estimated transition point agrees with that inferred from the particle-number imbalance and lies in a regime where single-particle skin modes persist. At strong disorder, extensive magic coexists with area-law entanglement.
\end{abstract}

\maketitle
\raggedbottom

\section{Introduction}\label{sec:intro}

In the clean Hatano-Nelson (HN) chain~\cite{HatanoNelson1996,HatanoNelson1997}, nonreciprocal hopping localizes a macroscopic fraction of the single-particle right eigenstates at one boundary under open boundary conditions (OBC).
This non-Hermitian skin effect~\cite{MartinezAlvarez2018,Yao2018,Kunst2018,Bergholtz2021,OkumaSato2023} is associated with nonzero spectral winding about a reference energy in a point gap under periodic boundary conditions (PBC)~\cite{Gong2018,Okuma2020,ZhangYangFang2020}.
After a N\'eel quench in the clean open chain, evolution conditioned on the absence of quantum jumps~\cite{Daley2014,Ashida2020} leads to edge accumulation and area-law entanglement~\cite{Kawabata2023}. Disorder introduces competition with Anderson localization~\cite{Jiang2019}. Under OBC and PBC, the half-chain entanglement entropy grows logarithmically with size at weak disorder and obeys an area law at strong disorder. At the transition under OBC it follows a power law~\cite{Li2026}. Nonreciprocal quasiperiodic chains exhibit similar transitions~\cite{LiYuLi2024}. Studies of interacting chains have examined spectral statistics, entanglement, and particle-number imbalance~\cite{Hamazaki2019,Suthar2022,WangSuthar2023,Orito2022,Orito2023,Mak2024,Suthar2025}. After a quench in an interacting open chain, the late-time entanglement entropy obeys an area law in the skin-effect phase and a volume law in the many-body-localized phase~\cite{Gliozzi2025}.

The scaling of the half-chain entanglement entropy alone does not determine the nonstabilizerness, or magic, of the full state. Stabilizer states can exhibit volume-law entanglement while admitting efficient classical simulation under Clifford dynamics~\cite{Gottesman1998,Aaronson2004}. Conversely, monitored free fermions can exhibit extensive magic with area-law entanglement~\cite{WangYangZhouChen2025}. In the HN chain, edge accumulation suppresses number fluctuations at nearly empty and nearly filled sites. Anderson-localized orbitals can span several sites within either half, allowing local occupations to fluctuate even when the halves are weakly entangled.

Magic is a resource for universal quantum computation with stabilizer operations~\cite{Bravyi2005,Veitch2014}. The stabilizer R\'enyi entropies (SREs) quantify magic in many-body systems~\cite{Leone2022}. They vanish only for stabilizer states, are invariant under Clifford unitaries, and can be measured~\cite{Oliviero2022npj,HaugKim2023}. Studies of magic dynamics include random circuits~\cite{TurkeshiTirritoSierant2025}, quantum quenches~\cite{Rattacaso2023}, and monitored systems~\cite{Bejan2024,Fux2024,Tirrito2025}. Extensive magic can develop in Anderson- and many-body-localized systems~\cite{Falcao2025}, and its growth has also been studied in Stark localization~\cite{LiStark2025}. In non-Hermitian systems, previous work has addressed $\mathcal{PT}$-symmetric chains~\cite{Moca2025}, all-to-all models~\cite{Dowarah2026}, and few-qubit systems~\cite{MartinezAzcona2025,Wu2026,Wu2026b}. It remains unclear how the accumulation of single-particle modes at one boundary constrains the magic of a many-body state at finite filling.

In this work, we show that the scaling of magic can differ between many-body eigenstates of the same HN chain even when all single-particle modes accumulate at one edge. We derive an upper bound on the magic density that vanishes when the spatial average of the on-site number variances tends to zero. For the clean open chain at half filling, we prove that typical many-body eigenstates have subextensive magic at any fixed nonzero uniform hopping asymmetry. The ground state retains a broad region of fluctuating occupations at moderate asymmetry. Our numerical results support extensive ground-state magic with a density that can exceed its value on the ring.
After a N\'eel quench, increasing disorder inhibits transport to the edge and allows number fluctuations to spread from the interface between nearly full and nearly empty regions into the bulk. The critical disorder strength inferred from the magic density agrees with estimates from the particle-number imbalance and the half-chain entanglement entropy~\cite{Li2026}. Single-particle skin modes persist near this transition. At strong disorder, the data support extensive magic even though the entanglement between the two halves obeys an area law.

\section{Model and observables}\label{sec:model}

\subsection{Hatano-Nelson Hamiltonian and boundary conditions}\label{sec:hn}

We consider $N/2$ hard-core bosons on an open chain of $N$ sites,
\begin{equation}
H=-J\sum_{j=1}^{N-1}\left(e^{g}\sigma^+_{j+1}\sigma^-_j+e^{-g}\sigma^+_j\sigma^-_{j+1}\right)+\sum_{j=1}^{N}\varepsilon_j\,\hat n_j,
\label{eq:H}
\end{equation}
where $J>0$ sets the hopping scale and $\sigma_j^\pm$ raise and lower the occupation. The number operator $\hat n_j=\sigma_j^+\sigma_j^-$ has eigenvalues $n_j=0,1$, and magic refers to the $N$ site qubits.
For $g>0$, hopping to the right is enhanced by $e^{g}$ and hopping to the left is suppressed by $e^{-g}$. Here $g$ is the imaginary vector potential of Hatano and Nelson~\cite{HatanoNelson1996}.
The on-site energies $\varepsilon_j$ are independent random variables, uniformly distributed in $[-W/2,W/2]$, so that $W$ measures the strength of the disorder.
Under OBC, the Jordan-Wigner transformation~\cite{JordanWigner1928} maps Eq.~\eqref{eq:H} to free spinless fermions.
Unless specified otherwise, PBC denotes periodic boundary conditions for the fermions. We add the hopping between sites $N$ and $1$ with the same amplitudes as in the bulk.
For the qubits the Jordan-Wigner transformation multiplies this hopping by $(-1)^{N/2-1}$ at half filling.
Conversely, periodic boundary conditions on the spins give antiperiodic fermions for even $N/2$ and periodic fermions for odd $N/2$.

Under OBC the imaginary gauge transformation~\cite{HatanoNelson1996} generated by $\hat X=\sum_j j\,\hat n_j$ gives
\begin{equation}
H=e^{g\hat X}H_0\,e^{-g\hat X},\qquad H_0=H|_{g=0},
\label{eq:gauge}
\end{equation}
for every realization of $\varepsilon_j$, and $H_0$ is Hermitian.
Thus the OBC spectrum is real. Each normalized eigenstate $\ket{\psi_0}$ of $H_0$ gives right and left eigenvectors $\ket R=e^{g\hat X}\ket{\psi_0}$ and $\ket L=e^{-g\hat X}\ket{\psi_0}$ at the same energy, with $\langle L|R\rangle=1$.

For a configuration $\bm n$ with $\hat n_j\ket{\bm n}=n_j\ket{\bm n}$ and particles at $x_1,\ldots,x_{N/2}$, $X(\bm n)=\sum_j j n_j=\sum_a x_a$ is $N/2$ times the center-of-mass coordinate~\cite{Mu2020} and, up to a constant, the charge dipole moment relative to a uniform background~\cite{Gliozzi2024}.
The transformation multiplies each amplitude by $e^{gX(\bm n)}$ without changing its phase~\cite{WangSuthar2023,Shimomura2024}.
The occupation probabilities in the normalized right eigenstate are
\begin{equation}
p_g(\bm n)=\frac{e^{2gX(\bm n)}\,p_0(\bm n)}{\sum_{\bm n'}e^{2gX(\bm n')}\,p_0(\bm n')},
\label{eq:reweight}
\end{equation}
where $p_0(\bm n)=|\langle\bm n|\psi_0\rangle|^2$. We write $\langle f\rangle_g=\sum_{\bm n}p_g(\bm n)f(\bm n)$ for configuration averages.
At fixed $\ket{\psi_0}$, differentiation gives
\begin{equation}
 \frac{\partial\langle X\rangle_g}{\partial g}
 =2\big(\langle X^2\rangle_g-\langle X\rangle_g^2\big)\geq0 .
 \label{eq:dipole}
\end{equation}
Whenever $X$ fluctuates, increasing $g$ shifts the mean position of the particles to the right. This monotonicity need not extend to the magic.

On a ring the transformation introduces factors $e^{\pm gN}$ on the boundary bond, so that the imaginary vector potential cannot be removed~\cite{HatanoNelson1996}.
For $W>0$, $H_0$ is the one-dimensional Anderson model, in which all single-particle modes are localized~\cite{Anderson1958}.
Under PBC, modes with localization length greater than $1/|g|$ delocalize and acquire complex energies~\cite{HatanoNelson1996,HatanoNelson1997,Brouwer1997}. A scaling theory of this transition was given in Ref.~\cite{KawabataRyu2021}.
Under OBC these modes accumulate at the edge favored by the hopping asymmetry.

\begin{figure}[!tbp]
\includegraphics[width=\columnwidth]{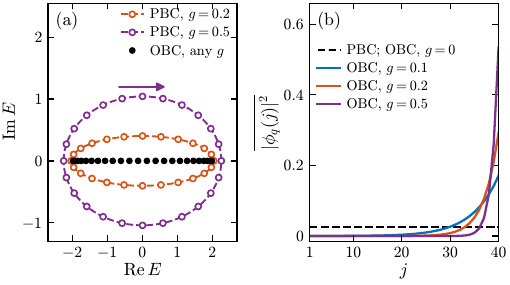}
\caption{Single-particle spectrum and eigenstates of the clean HN chain.
(a)~Spectrum for $N=24$ under PBC (open symbols) and OBC (filled symbols). The arrow above the $g=0.5$ ellipse indicates the direction of increasing $k$.
(b)~Mean site weight $N^{-1}\sum_q|\phi_q(j)|^2$ of the normalized OBC right eigenvectors at $N=40$.
The dashed line at $1/N$ also gives the PBC result for every $g$.}
\label{fig:spectrum}
\end{figure}

\subsection{Magic, number fluctuations, and entanglement}\label{sec:magic}

The $d^2$ Pauli strings $P$ are tensor products of $\mathbf{1},X,Y,Z$ on $N$ qubits, with $d=2^N$.
For a normalized pure state $\ket\psi$, $\Xi_P=|\langle\psi|P|\psi\rangle|^2/d$ is a probability distribution over these strings. The SREs are defined as~\cite{Leone2022}
\begin{align}
M_n&=\frac{1}{1-n}\ln\sum_P\Xi_P^{\,n}-\ln d,\label{eq:SRE}\\
M_1&=-\sum_P\Xi_P\ln\Xi_P-\ln d.\nonumber
\end{align}
The limit $n\to1$ gives the Shannon stabilizer entropy $M_1$. For $0<n<\infty$, $M_n$ vanishes precisely on stabilizer states, is invariant under Clifford unitaries, is additive under tensor products, and satisfies $M_n<N\ln2$~\cite{Leone2022}.

We evaluate the SRE, site occupations, and entanglement entropy in the same normalized pure state.
After a quench this is the state conditioned on the absence of quantum jumps [Eq.~\eqref{eq:quench}].
A normalized right eigenstate $\ket{\hat R}=\ket R/\|\ket R\|$ is stationary under this evolution up to a phase.
We use $M_n(\hat R)$ with $\Xi_P=|\langle\hat R|P|\hat R\rangle|^2/d$, as in other non-Hermitian systems~\cite{Moca2025,Dowarah2026,MartinezAzcona2025}.
We do not use the biorthogonal SRE to quantify the magic of $\ket{\hat R}$ because it can be positive even when $\ket{\hat R}$ is a stabilizer state (Appendix~\ref{app:bio}).
The same distinction applies to the mean occupation $\rho_j=\langle\hat n_j\rangle$ in the normalized state. For an OBC right eigenstate, $\rho_j=\sum_{\bm n}n_jp_g(\bm n)$ can vary with $g$ through Eq.~\eqref{eq:reweight}~\cite{Shen2025}.
In the biorthogonal expectation value~\cite{Brody2014} the two gauge factors cancel, since $\hat n_j$ commutes with $\hat X$.
For the eigenvector pair of Sec.~\ref{sec:hn}, $\langle L|\hat n_j|R\rangle=\langle\psi_0|\hat n_j|\psi_0\rangle$ is independent of $g$.
The normalization of the biorthogonal Pauli distribution involves the Petermann factor~\cite{Petermann1979}.

The total magic is $M_1$ and its density is $m=M_1/N$~\cite{Lami2023}. Overlines denote averages over the indicated eigenstates, times, or disorder realizations. At fixed size, hoppings, and disorder realization, we define
\begin{equation}
\Delta m=m_{\rm PBC}-m_{\rm OBC}.
\label{eq:dm}
\end{equation}
Positive $\Delta m$ means less magic under OBC. For independent eigenstate samples, $\overline{\Delta m}=\overline m_{\rm PBC}-\overline m_{\rm OBC}$. We compare quenches at equal times from the same initial state.

Since $\hat n_j^2=\hat n_j$, the density profile fixes the on-site number variance~\cite{YagoMalo2018,Rispoli2019} and its sum over sites,
\begin{equation}
 v_j=\langle \hat n_j^2\rangle-\rho_j^2=\rho_j(1-\rho_j),
 \qquad w=\sum_{j=1}^N v_j .
 \label{eq:width}
\end{equation}
For a single site $v_j$ equals the subsystem particle-number variance studied by D\'ora and Moca~\cite{DoraMoca2022}. For larger subsystems the variance also includes intersite covariances, which cancel the on-site contributions to the total number variance at fixed filling. Extensive magic requires $w$ to grow linearly with $N$, as we show in Sec.~\ref{sec:clean_mech}.
To compare these fluctuations and the total magic with entanglement between the two halves, we take $A=\{1,\ldots,N/2\}$ and denote its complement by $\bar A$. The half-chain entanglement entropy is the von Neumann entropy $S_{N/2}=-{\rm Tr}(\rho_A\ln\rho_A)$ of the reduced density matrix $\rho_A={\rm Tr}_{\bar A}\ket{\psi}\bra{\psi}$~\cite{Kawabata2023,Li2026}. The same bipartition gives one bond between the two halves under OBC and two under PBC.

\subsection{Numerical methods}

For fermionic Gaussian states the squared Pauli expectation values are determinants of submatrices of the Majorana covariance matrix. Exact sampling from $\Xi_P$~\cite{Collura2024} gives unbiased estimates of $M_1$ up to $N=1024$ for eigenstates and quenches in the clean chain. Appendix~\ref{app:m2} compares $M_1$ with the stabilizer $2$-R\'enyi entropy $M_2$~\cite{Leone2022}. For Slater determinants we compute $S_{N/2}$ from the eigenvalues of the single-particle correlation matrix restricted to $A$~\cite{Li2026}.

\begin{figure*}[t]
\includegraphics[width=\textwidth]{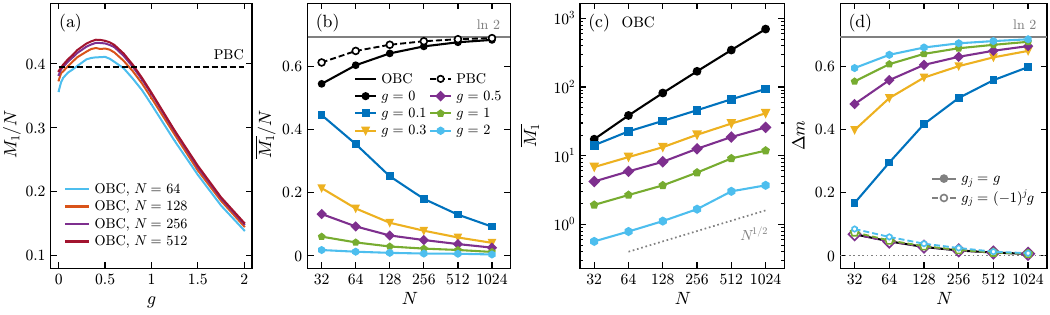}
\caption{Magic of half-filled right eigenstates of the clean chain.
(a)~Ground-state magic density versus $g$ under OBC. The PBC value is independent of $g$ and is shown for $N=512$. We use the PBC value at each $N$ to compute $\Delta m$.
(b)--(d)~Typical many-body eigenstates for $N=32$, $64$, $128$, $256$, $512$, and $1024$.
(b)~Mean magic density for both boundary conditions. The PBC data are the same for all $g$. The horizontal lines in (b) and (d) mark $\ln2$.
(c)~Mean total magic under OBC. The dotted line is proportional to $N^{1/2}$.
(d)~Mean difference $\overline{\Delta m}$ for the uniform chain in (b) and for the alternating chain at $g=0.5$, $1$, and $2$ (open symbols, dashed lines).
In (b)--(d) we average over 256 uniformly sampled half-filled eigenstates per point, using the same states for all $g$ on the uniform ring.
Error bars give one standard error.}
\label{fig:static}
\end{figure*}

For $gN\gtrsim30$, the exponential factors in Eq.~\eqref{eq:reweight} can amplify roundoff errors in small amplitudes. We use ball arithmetic~\cite{Johansson2017} and mixed precision for the clean chain.
For the late-time evolution of large open chains, we evaluate the dynamical phases at 160-bit precision.
We split the occupied-orbital matrix of the Hermitian reference state into upper and lower halves $U,V$ and form $B=UV^{-1}$ for nonsingular $V$.
We orthonormalize the columns of $\binom{B_g}{\mathbf{1}_{N/2}}$ by QR decomposition, where $(B_g)_{ij}=B_{ij}e^{g(i-j-N/2)}$.
For $g>0$ and $128\le N\le1024$ in Fig.~\ref{fig:quench}~(c), we restrict $B_g$ to a central block containing all entries of modulus above $10^{-15}$ and omit the nearly empty and nearly filled regions after orthonormalization.
In 48 checks against the full projector, all matrix elements agree to within $3.7\times10^{-8}$.
For the disordered open chain we propagate the orbitals by matrix exponentiation and periodically reorthonormalize them by QR decomposition, starting at the boundary where particles accumulate~\cite{CoxHigham1998}. We check the stability of the occupied-orbital projector by halving the interval between QR decompositions. For the first 64 realizations at each $(N,W)$ in Fig.~\ref{fig:dislate}~(a)--(c), the change in each projector entry is below $4\times10^{-8}$. Appendix~\ref{app:fss} summarizes the stability checks for the late-time magic density and the estimated critical disorder strength.

%=====================================================================
\section{Clean Hatano-Nelson chain}\label{sec:clean}

\subsection{Skin modes and the many-body density}\label{sec:skin}

In the clean chain ($W=0$) we set $J=1$ and measure time $t$ in units of $1/J$, with $\hbar=1$. We take $g\ge0$ since reflection reverses $g$ and preserves the magic while interchanging the two N\'eel configurations. On the ring the eigenstates are plane waves $e^{ikj}/\sqrt N$ with $k=2\pi q/N$, $q=0,\ldots,N-1$, and energies
\begin{equation}
E(k)=-2\cosh g\cos k+2i\sinh g\sin k.
\label{eq:dispersion}
\end{equation}
For $g>0$, as $k$ runs through the Brillouin zone, $E(k)$ winds once around each point inside the ellipse in Fig.~\ref{fig:spectrum}~(a)~\cite{Okuma2020,ZhangYangFang2020}.
On the open chain the energies $-2\cos k_q$, with $k_q=\pi q/(N+1)$ for $q=1,\ldots,N$, remain real and independent of $g$. The envelope of $\phi_q(j)\propto e^{gj}\sin(k_qj)$ accounts for the concentration of weight at the right edge in Fig.~\ref{fig:spectrum}~(b).

At finite filling the Pauli principle limits the occupation of each site to one fermion~\cite{Mu2020,Alsallom2021}.
Under OBC the right orbitals are nonorthogonal for $g>0$, so their individual weights do not add up to the many-body density~\cite{Shen2025}.
Although all orbitals share the envelope $e^{gj}$, the density also depends on the weights $p_0(\bm n)$ in Eq.~\eqref{eq:reweight}. The occupied modes thus affect the extent of number fluctuations at fixed $g$ and filling.

\subsection{Magic of many-body eigenstates}\label{sec:clean_eig}

We specify many-body eigenstates by their occupied modes, even at degeneracies. The half-filled ground state occupies the $N/2$ modes of lowest energy under OBC~\cite{Mu2020,DoraMoca2022} or lowest $\operatorname{Re}E(k)$ under PBC~\cite{HatanoNelson1997,ZhangDenner2022}. The PBC Fermi sea is independent of $g$ [Eq.~\eqref{eq:dispersion}]. For $N$ divisible by four, the two choices $k=\pm\pi/2$ at the Fermi level give complex-conjugate states with identical magic.
Under OBC the ground-state magic density rises with increasing hopping asymmetry, reaches a broad maximum, and then falls, as seen in Fig.~\ref{fig:static}~(a). At fixed $g$, the curves for the larger chains nearly coincide. This weak size dependence of the magic density supports a volume law for $M_1$ on the open chain, as on the ring.

The initial rise in $m_{\rm OBC}$ occurs even as particles accumulate toward the right edge and the spatially averaged number variance $w/N$ decreases. For the finite chains studied, $\Delta m$ changes sign twice as $g$ increases. The open chain has a higher magic density than the ring between the two crossings and a lower one outside this interval. As the chain grows, the first crossing shifts toward the Hermitian limit while the second shifts only slightly. The single-particle modes remain localized at the same edge across both crossings.

\begin{figure*}[t]
\includegraphics[width=\textwidth]{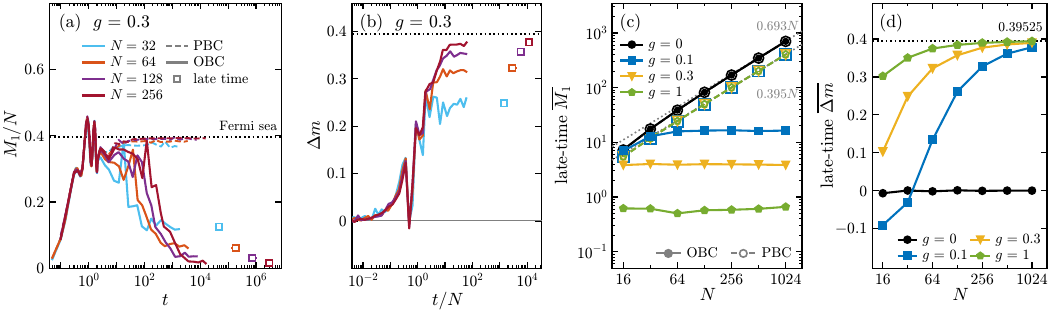}
\caption{N\'eel quench of the clean HN chain.
(a)~Magic density versus time for $g=0.3$, with solid lines for OBC and dashed lines for PBC.
(b)~$\Delta m$ versus $t/N$ for the same sizes and $g$, comparing the two boundary conditions at equal times.
We average the curves in logarithmic time bins, retaining the individual data points at $t\le2$ in (a).
Open squares mark $\overline m_{\rm OBC}$ in (a) and $\overline{\Delta m}$ in (b) at the geometric midpoint of the averaging window.
(c)~Late-time average of the total magic versus $N$ for PBC (open symbols) and OBC (filled symbols). The dotted lines show $N\ln2$ and $N m_{\rm sea}(1/2)$.
(d)~Late-time mean $\overline{\Delta m}$ from (c).
All four panels use the same 80 random times in $[32N^2,64N^2]$ at each $N$ for the late-time averages. We take the difference at equal times before averaging.
Horizontal bars on the squares span the window. Vertical bars give one standard error over times. The horizontal dotted line in (a), (b), and (d) marks the half-filled Fermi-sea value $m_{\rm sea}(1/2)\simeq0.39525$.}
\label{fig:quench}
\end{figure*}

The second sign change can be understood from the filling dependence of the ground-state magic on the ring. We write $m_{\rm sea}(\rho)$ for the magic density at filling $\rho$.
At $N=512$, it rises from $0.395$ at half filling to $0.4963(8)$ at quarter filling and falls to $0.1964(3)$ at filling $1/32$.
We sampled 512 Pauli strings at the two lower fillings and 192 at each of 21 other fillings.
We interpolate linearly, using particle-hole symmetry above half filling.
For $g=0.5$, $1$, and $2$, the local-density estimate $N^{-1}\sum_j m_{\rm sea}(\rho_j)$ gives $0.439$, $0.357$, and $0.153$, respectively, slightly above the OBC values.
At moderate $g$ there are regions with fillings near $1/4$ and $3/4$, where $m_{\rm sea}$ exceeds its half-filled value. At large $g$ much of the chain is nearly empty or full.
The local-density estimate reproduces the second sign change but misses the finite-size difference at $g=0$, where every site has mean occupation $1/2$ in both chains. In general, magic is not additive over sites.

To study typical many-body eigenstates at half filling, we sample uniformly from all $\binom{N}{N/2}$ sets of occupied modes without restricting the energy. We sample standing waves of $H_0$ under OBC and plane waves under PBC independently, keeping each set fixed as $g$ varies. We compute $M_1$ for each normalized right eigenstate before averaging.
Under PBC the mean magic density approaches $\ln2$ with increasing size, as seen in Fig.~\ref{fig:static}~(b). We obtain $0.68904(8)$ at $N=1024$ with four Pauli strings per eigenstate.
The resulting volume law for $M_1$ under PBC is analogous to that for the half-chain entanglement entropy of typical free-fermion eigenstates~\cite{Vidmar2017}.

Under OBC the mean magic density of typical eigenstates follows a similar trend at $g=0$ but decreases with $N$ at $g>0$.
At $g=0.5$ and $N=1024$, the same open chain has a magic density of $0.43874(44)$ in the ground state and a mean of $0.02525(62)$ in typical eigenstates.
For typical eigenstates, $\overline{\Delta m}$ reaches $0.66379(63)$ at this point in Fig.~\ref{fig:static}~(d), consistent with a limit of $\ln2$.
For $g>0$ the mean total magic of typical eigenstates under OBC, $\overline{M_1}$, grows approximately as $N^{1/2}$ over the range of sizes shown in Fig.~\ref{fig:static}~(c).
This sublinear growth accounts for the decrease in the mean magic density $\overline m=\overline{M_1}/N$ with increasing $N$.

To test whether local nonreciprocity alone can explain the boundary sensitivity of the magic density in typical eigenstates, we compare the uniform chain with a chain in which the hopping asymmetry alternates in sign.
Setting $g_j=(-1)^jg$ on bond $(j,j+1)$ preserves the magnitude of the asymmetry on each bond while canceling the directional bias over every pair of consecutive bonds.
For even $N$, the transformation $H=e^{g\hat s}H_0e^{-g\hat s}$ with $\hat s=\sum_{j\ {\rm odd}}\hat n_j$ applies under both boundary conditions.
The single-particle gauge factors alternate between $1$ and $e^g$, so their ratio remains bounded as $N$ grows and no skin effect develops under OBC. The spectrum is real and its winding vanishes.
At $g=0.5$, $\overline{\Delta m}$ for typical eigenstates falls from $0.068$ to $0.00559(14)$ as $N$ increases from $32$ to $1024$. In Fig.~\ref{fig:static}~(d) this decay resembles that at $g=0$, while the uniform chain at $g=0.5$ exhibits an increase from $0.480$ to $0.664$. Thus local nonreciprocity alone does not account for the persistent boundary sensitivity of typical eigenstates in the uniform chain.

\subsection{Magic after a N\'eel quench}\label{sec:clean_quench}

\begin{figure*}[t]
\includegraphics[width=\textwidth]{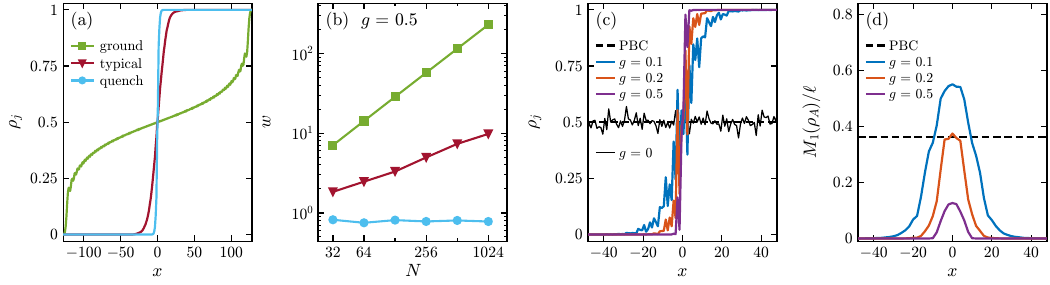}
\caption{Density profiles, number fluctuations, and magic in the clean open chain.
(a)~Site occupations $\rho_j$ at $N=256$ and $g=0.5$ in the ground state, in typical eigenstates, and after the N\'eel quench.
(b)~Sum $w$ of on-site variances at $g=0.5$. In (a) and (b) the averages use the 256 typical eigenstates of Fig.~\ref{fig:static} or the 80 late times of Fig.~\ref{fig:quench} at each $N$. We compute $w$ for each state before averaging.
(c)~Site occupations $\rho_j$ for $N=256$ at $t=32N$ after the quench. The dashed line marks the mean filling $1/2$ on the ring.
(d)~Block magic density $M_1(\rho_A)/\ell$ from Eq.~\eqref{eq:SREA} for $\ell=12$ consecutive sites in the states with $g>0$ in (c). The dashed line gives the PBC value at $g=0.2$ and $t=32N$ for the central block and its translations by an even number of sites. Under OBC we sample 2000 Pauli strings per block. For each $g>0$ the estimate for the central block agrees with the exact sum within one standard error.
In (a), (c), and (d), $x$ is the position of the site or block center relative to the chain midpoint in lattice spacings.}
\label{fig:mech}
\end{figure*}

We next study the magic generated from the N\'eel state $\ket{\Neel}$, the charge density wave with every even site occupied~\cite{Kawabata2023}.
We use the normalized nonunitary evolution~\cite{Daley2014,Ashida2020}
\begin{equation}
\ket{\psi(t)}=\frac{e^{-iHt}\ket{\Neel}}{\|e^{-iHt}\ket{\Neel}\|}.
\label{eq:quench}
\end{equation}
The initial N\'eel state has $M_1=0$ because it is a stabilizer state. At $g=0.3$ the curves in Fig.~\ref{fig:quench}~(a) nearly coincide at early times and separate as $m$ approaches $0.39$ under PBC and drops rapidly under OBC. The rise of $\Delta m$ at nearly the same $t/N$ for all sizes in Fig.~\ref{fig:quench}~(b) indicates an onset time approximately proportional to $N$.
The earliest sampled times at which $\Delta m>0.20$ correspond to $t/N=0.797$, $0.773$, $0.758$, and $0.754$ for $N=32$, $64$, $128$, and $256$, respectively.

Under PBC, the N\'eel state occupies one orbital in each pair of momenta $k$ and $k+\pi$, with $0\le k<\pi$.
For $g>0$ the ratio of the magnitudes of the amplitudes at $k+\pi$ and $k$ is $\exp[-4t\sinh g\sin k]$.
As $t\to\infty$, the occupations of all modes with $0<k<\pi$ approach unity. The remaining orbital is a superposition of the $k=0$ and $\pi$ modes with a relative phase that evolves at angular frequency $4\cosh g$. For the sizes studied a momentum shift of $-\pi/2$ is a product of on-site Clifford gates. It maps the occupied interval to the half-filled Fermi sea up to the superposition at its two Fermi points, which allows residual oscillations in the finite-size magic.
Extrapolating the ground-state magic density under PBC linearly in $1/N$ for successive pairs of sizes $(N,2N)$ with $N=128$, $256$, and $512$ gives $0.395276$, $0.395254$, and $0.395249$.
These extrapolations give the half-filled reference $m_{\rm sea}(1/2)\simeq0.39525$ in the large-$N$ limit. At $N=1024$ the late-time PBC averages for $g=0.1$, $0.3$, and $1$ lie between $0.3937$ and $0.3951$.

Under OBC, the N\'eel state is an eigenstate of $\hat X$, so that Eq.~\eqref{eq:gauge} gives
\begin{equation}
\ket{\psi(t)}\propto e^{g\hat X}e^{-iH_0t}\ket{\Neel}
\label{eq:quench_gauge}
\end{equation}
also in the presence of disorder.
Thus Eq.~\eqref{eq:reweight} applies at each time, with $p_0(\bm n,t)=|\langle\bm n|e^{-iH_0t}|\Neel\rangle|^2$.
The same weights enter the inverse participation ratio $\sum_{\bm n} p_g(\bm n,t)^2$ for quenches from product states in the occupation basis~\cite{Gliozzi2024}.

The real OBC spectrum leads to quasiperiodic evolution.
For each $N$ we average the magic of the instantaneous pure states at 80 times drawn uniformly in $[32N^2,64N^2]$, using the same times for both boundary conditions and all $g$.
To check the dependence on the averaging window, we sample 80 additional times in $[128N,256N]$.
At $g=0.3$ the two estimates of $\overline{\Delta m}$ differ by at most $1.21$ combined standard errors for $32\le N\le256$.
At $g=0.1$ and $N=256$ the OBC average $\overline M_1$ falls from $19.67(62)$ in the earlier window to $16.62(23)$ in the later one.
This comparison neither determines a relaxation exponent nor gives an infinite-time average at fixed $N$.
At $g=0.3$ we sample 80 and 64 Pauli strings per state at $N=32$ and $64$, respectively.
At $g=0.1$, $0.3$, and $1$ we sample 16, 48, and 128 Pauli strings per OBC state, respectively, for $128\le N\le1024$.
On the ring at these values of $g$ we use 64, 32, 16, and 8 strings per time for the four successive sizes.

For each $g>0$ studied, the late-time mean total magic $\overline{M_1}$ under OBC varies little with $N$ for the larger chains in Fig.~\ref{fig:quench}~(c), consistent with subextensive magic.
As the open-chain magic density decreases with $N$, the difference $\overline{\Delta m}$ in Fig.~\ref{fig:quench}~(d) approaches the magic density of the half-filled Fermi sea, $m_{\rm sea}(1/2)$.
This size dependence resembles that of $\overline{\Delta m}$ for typical eigenstates. For weak uniform hopping asymmetry and small $N$, the mean magic density can be higher under OBC than under PBC. For $g=0$, both boundary conditions yield extensive magic with $\overline{\Delta m}=-0.00007(26)$ at $N=1024$. Alternating nonreciprocity likewise gives a late-time difference consistent with zero. At $g=0.3$ and $N=512$ it is $0.00044(43)$, compared with $0.38582(55)$ in the uniform chain.

\subsection{Bounds on magic from occupation fluctuations}\label{sec:clean_mech}

At fixed $g>0$, all single-particle right eigenstates of the clean open chain share the same exponential envelope, yet the scaling of magic depends strongly on the many-body state. This distinction is reflected in the density profiles in Fig.~\ref{fig:mech}~(a). The ground-state density varies smoothly across the bulk, consistent with bosonization at small $g$~\cite{DoraMoca2022}. In typical eigenstates most sites in the left half are nearly empty and those in the right half nearly full. The domain wall is even sharper after the quench~\cite{Kawabata2023,Li2026}.

A site with a definite occupation factors out of the many-body state as a single-qubit stabilizer state and contributes no magic. As edge accumulation drives $\rho_j$ toward zero or one, the on-site variance $v_j=\rho_j(1-\rho_j)$ tends to zero. The sum $w=\sum_j v_j$ in Eq.~\eqref{eq:width} thus measures the number fluctuations that remain throughout the chain.
Over the sizes studied, $w$ in Fig.~\ref{fig:mech}~(b) and the total magic $M_1$ in Figs.~\ref{fig:static} and~\ref{fig:quench} exhibit similar scaling. Both grow linearly with $N$ in the ground state, whereas their averages over typical eigenstates grow approximately as $N^{1/2}$. After the N\'eel quench, both late-time averages vary little with $N$ for the larger chains. We therefore use the occupation probabilities to derive an upper bound on $M_1$ in terms of the on-site variances.

For a pure state $\ket\psi$, the participation entropy $S_{\rm p}=H_{\rm Sh}(\bm n)=-\sum_{\bm n} p(\bm n)\ln p(\bm n)$ is the Shannon entropy of the occupation probabilities $p(\bm n)=|\langle\bm n|\psi\rangle|^2$~\cite{LuitzAlet2014}. It bounds the half-chain entanglement entropy~\cite{DeTomasiKhaymovich2020,SzaszSchagrin2026}. Dephasing $\rho_A$ in the occupation basis cannot decrease its entropy~\cite{NielsenChuang2000}, so $S_{N/2}\le H_{\rm Sh}(\bm n_A)$, where $\bm n_A$ specifies the occupations in the left half. The marginal entropy is at most $S_{\rm p}$, so $S_{N/2}\le S_{\rm p}$.

Previous work relates magic to multifractal flatness averaged over the Clifford orbit~\cite{TurkeshiSchiroSierant2023} and to participation entropies at other R\'enyi indices~\cite{BMSA2025,TirritoTransport}. Here we bound $M_1$ in terms of $S_{\rm p}$ by identifying the sites flipped by each Pauli string. For binary vectors $\bm a$ and $\bm b$, write $P\propto\bigotimes_j X_j^{a_j}Z_j^{b_j}$. Up to an overall phase, $P$ maps $\ket{\bm n}$ to $(-1)^{\bm b\cdot\bm n}\ket{\bm n\oplus\bm a}$, where $\oplus$ denotes addition modulo two at each site. Summing $\Xi_P$ over $\bm b$ cancels the cross terms by orthogonality of the signs, giving
\begin{equation*}
 \sum_{\bm b}\Xi_P=\sum_{\bm n}p(\bm n)\,p(\bm n\oplus\bm a).
\end{equation*}
Thus, for $P$ drawn from $\Xi_P$, the vector $\bm a$ of flipped sites has the same distribution as $\bm n\oplus\bm n'$ for two independent configurations drawn from $p$. This also follows from the Bell measurement representation of $\Xi_P$ on $\ket\psi\otimes\ket{\psi^*}$~\cite{Hoshino2026}.

For each $\bm a$ there are at most $2^N$ choices of $\bm b$, so the conditional entropy of $\bm b$ cannot exceed $N\ln2$. Applying the chain rule for Shannon entropy to Eq.~\eqref{eq:SRE} gives
\begin{equation}
\begin{aligned}
 M_1&=H_{\rm Sh}(\bm a)+H_{\rm Sh}(\bm b\mid\bm a)-N\ln2\\
    &\le H_{\rm Sh}(\bm a)=H_{\rm Sh}(\bm n\oplus\bm n')\\
    &\le H_{\rm Sh}(\bm n,\bm n')=2S_{\rm p}.
\end{aligned}
\label{eq:bounds}
\end{equation}
The last inequality holds because the two configurations determine $\bm n\oplus\bm n'$, and independence gives the final equality. The factor of two is optimal even at half filling. For $\sqrt{1-\epsilon}\ket{01}+\sqrt{\epsilon}\ket{10}$, direct evaluation gives $M_1=-2\epsilon\ln\epsilon+O(\epsilon)$ and $S_{\rm p}=-\epsilon\ln\epsilon+O(\epsilon)$ as $\epsilon\to0^+$.

The intermediate bound $M_1\le H_{\rm Sh}(\bm a)$ retains the spatial information needed to relate magic to number fluctuations. A flip at site $j$ requires opposite occupations in the two configurations. Each ordering has probability $\rho_j(1-\rho_j)$, so
\begin{equation*}
 \Pr\nolimits_{\Xi}(a_j=1)=\Pr(n_j\ne n'_j)=2\rho_j(1-\rho_j)=2v_j.
\end{equation*}
This identity also follows from $\mathbb E_{\Xi}(-1)^{a_j}=\langle Z_j\rangle^2$~\cite{Gross2021}. Summing over sites gives the mean Hamming distance $2w$ between configurations~\cite{ViolaBrown2007,OritoImura2021}.
Even when occupations at different sites are correlated, subadditivity gives $H_{\rm Sh}(\bm a)\le\sum_j H_{\rm Sh}(a_j)=\sum_j h(2v_j)$, where $h(x)=-x\ln x-(1-x)\ln(1-x)$. By concavity of this binary entropy,
\begin{equation}
M_1\le\sum_{j=1}^{N}h(2v_j)\le N\,h\!\left(\frac{2w}{N}\right).
\label{eq:vbound}
\end{equation}
The density profile alone thus bounds the magic of any pure state. As a site becomes empty or full, its contribution $h(2v_j)$ tends to zero. If edge accumulation confines appreciable fluctuations to a vanishing fraction of sites, $w/N\to0$ and hence $m\to0$. A finite $w/N$ permits extensive magic but gives no positive lower bound on $m$. Concavity also gives $\overline m\le h(2\overline w/N)$ for averages over eigenstates, times, or disorder realizations.

The particle-number imbalance depends only on the mean number of particles in each half. Following Ref.~\cite{Alsallom2021}, with the opposite sign and a normalization by the number of sites, we define
\begin{equation}
 I=\frac{N_L-N_R}{N},\quad
 N_L=\sum_{j\le N/2}\rho_j,\quad N_R=\sum_{j>N/2}\rho_j .
 \label{eq:imbdef}
\end{equation}
At half filling $|I|\le1/2$ and the mean occupations in the two halves are $\mu_{L,R}=1/2\pm I$. Denoting the half containing $j$ by $s(j)$, we obtain the exact decomposition
\begin{equation}
 \frac{w}{N}=\frac14-I^2-\frac1N\sum_j(\rho_j-\mu_{s(j)})^2 .
 \label{eq:imbvar}
\end{equation}
The last term measures the spatial variation of the density within each half. At fixed imbalance this variation reduces $w/N$ relative to a profile that is uniform in each half. Since $h$ increases on $[0,1/2]$,
\begin{equation}
m\le \frac1N\sum_jh(2v_j)
 \le h\!\left(\frac{2w}{N}\right)
 \le h\!\left(\frac12-2I^2\right).
 \label{eq:imbmagic}
\end{equation}

When $|I|\to1/2$, almost all particles accumulate in one half and the magic density must vanish. A nonzero imbalance below saturation is compatible with extensive magic. The imbalance bound holds for any half-filled pure state, including interacting states. Concavity gives $\overline m\le h(2\overline w/N)\le h(1/2-2(\overline I)^2)$ after averaging. These bounds impose no monotonic relation between $w/N$ and $m$. In the ground state, increasing $g$ from $0$ to $0.5$ reduces $w/N$ and increases $m$ (Sec.~\ref{sec:clean_eig}).
To assess what the bound implies after the N\'eel quench in the clean chain at $g=0.3$, we evaluate $w$ and $M_1$ at the same 80 times as in Fig.~\ref{fig:quench}~(c).
Between $N=128$ and $1024$, $\overline w$ changes from $1.456(54)$ to $1.394(45)$ and $\overline M_1$ from $3.99(14)$ to $3.86(12)$.
Even if $\overline w$ remains bounded, Eq.~\eqref{eq:vbound} yields only $\overline M_1=O(\ln N)$. The nearly size-independent total magic is therefore a numerical finding.

Increasing $g$ narrows the domain wall in the postquench density profiles of Fig.~\ref{fig:mech}~(c). To probe the spatial variation of magic, we consider a block $A$ of $\ell$ consecutive sites with reduced density matrix $\rho_A$. We use the $n\to1$ limit of the SRE for mixed states~\cite{Leone2022,HaugTarabunga2026},
\begin{equation}
M_1(\rho_A)=\lim_{n\to1}\frac{1}{1-n}
\ln\frac{\sum_P|{\rm Tr}(\rho_AP)|^{2n}}{\sum_P|{\rm Tr}(\rho_AP)|^2},
\label{eq:SREA}
\end{equation}
where $P$ runs over Pauli strings on $A$. For pure $\rho_A$ this reduces to Eq.~\eqref{eq:SRE}. The SRE per site $M_1(\rho_A)/\ell$ peaks near the domain wall, as seen in Fig.~\ref{fig:mech}~(d). This quantity characterizes the reduced state and can be nonzero for mixtures of stabilizer states. Conversely, a nearly maximally mixed block can have a small SRE even when the global pure state has extensive magic, as in the Hermitian chain.

\subsection{State dependence of magic under the non-Hermitian skin effect}\label{sec:efp}

Extensive magic requires number fluctuations on a finite fraction of sites, as shown in Sec.~\ref{sec:clean_mech}. At moderate hopping asymmetry these fluctuations extend throughout the bulk in the ground state but concentrate near the interface in typical eigenstates, as seen in Fig.~\ref{fig:mech}~(a)~and~(b). The single-particle orbitals have the same exponential envelope in both cases. To trace the difference to the occupied orbitals, we return to Eq.~\eqref{eq:reweight}. At fixed $g$, the factor $e^{2gX(\bm n)}$ favors the same configurations in every eigenstate. The resulting edge accumulation depends on how strongly the corresponding Hermitian eigenstate suppresses these configurations.

For $g>0$, nonreciprocal hopping most strongly enhances the configuration $\bm n^*$ with all $N/2$ particles in the right half. At half filling this is the only configuration with an empty left half. Its probability $p_0(\bm n^*)$ in the Hermitian eigenstate is therefore the emptiness formation probability (EFP) of the left half~\cite{Shiroishi2001,Korepin2003}. Moving all particles from the left half to the right increases $2gX$ by $gN^2/2$. To compare this enhancement with the suppression of $\bm n^*$ in the Hermitian state, we examine the size dependence of the logarithmic EFP $-\ln p_0(\bm n^*)$~\cite{Stephan2014}.
The EFP bounds the mean displacement of the particles from $\bm n^*$. Writing $D=X(\bm n^*)-X(\bm n)$ and factoring out $e^{2gX(\bm n^*)}$ in Eq.~\eqref{eq:reweight}, we obtain $p_g(\bm n)=e^{-2gD}p_0(\bm n)/\langle e^{-2gD}\rangle_0$. The relative entropy of $p_g$ with respect to $p_0$ is nonnegative, and the denominator is at least $p_0(\bm n^*)$ because $D=0$ for $\bm n^*$. These two inequalities give
\begin{equation}
2g\langle D\rangle_g\le-\ln\langle e^{-2gD}\rangle_0\le -\ln p_0(\bm n^*).
\label{eq:efp}
\end{equation}

If $r$ particles occupy the left half, there are $r$ holes in the right half. The smallest displacement from $\bm n^*$ moves the $r$ particles nearest the midpoint by $r$ sites each, so $D\ge r^2$. Since $v_j\le\rho_j$ on the left and $v_j\le1-\rho_j$ on the right, we have $w\le2\langle r\rangle_g\le2\sqrt{\langle D\rangle_g}$, with $\langle r\rangle_g=N_L$. Equation~\eqref{eq:efp} then yields
\begin{equation}
 w\le\sqrt{-2\ln p_0(\bm n^*)/g},\qquad g>0 .
 \label{eq:efpwidth}
\end{equation}
At fixed $g>0$, a logarithmic EFP that grows more slowly than $N^2$ forces the mean density of particles on the left and of holes on the right to vanish. Hence $w/N\to0$ and Eq.~\eqref{eq:vbound} implies $m\to0$. For $g<0$ we exchange the two halves and replace $g$ by $|g|$.

The spatial distribution of the fluctuations gives a sharper bound on the total magic. A particle on the left and a hole on the right each contribute their distance $d_j=|j-(N+1)/2|$ from the midpoint to $D$. The same bounds on $v_j$ therefore give $\sum_jd_jv_j\le\langle D\rangle_g$. Applying $h(q)\le xq+\ln(1+e^{-x})$ with $q=2v_j$ and $x=\lambda d_j$ to Eq.~\eqref{eq:vbound} yields, for any $\lambda>0$,
\begin{equation}
 M_1\le 2\lambda\langle D\rangle_g+\frac{\pi^2}{6\lambda}.
 \label{eq:distancebound}
\end{equation}
Each half-integer distance occurs twice. By convexity, the midpoint sum of $\ln(1+e^{-\lambda x})$ on each half is bounded by its integral over $x\ge0$, which is $\pi^2/(12\lambda)$. Minimizing over $\lambda$ and using Eq.~\eqref{eq:efp} gives
\begin{equation}
 M_1\le 2\pi\sqrt{\frac{\langle D\rangle_g}{3}}
 \le \pi\sqrt{\frac{-2\ln p_0(\bm n^*)}{3g}},\qquad g>0.
 \label{eq:efpmagic}
\end{equation}
Retaining the distances removes the extra logarithm that would arise from replacing each $v_j$ by the spatial mean in Eq.~\eqref{eq:vbound}. The last inequality gives a finite bound only if $p_0(\bm n^*)>0$.

The dependence on the occupied orbitals becomes explicit in the clean open chain. For a Slater determinant of standing waves of $H_0$, reflection symmetry gives $p_0(\bm n^*)$ as the squared determinant of the occupied orbitals on the first $N/2$ sites. Factoring $\sqrt{2/(N+1)}\sin k_q$ out of each column leaves a Vandermonde determinant in $2\cos k_q$. With both products restricted to occupied modes, we obtain
\begin{equation}
p_0(\bm n^*)=\prod_q\frac{2\sin^2 k_q}{N+1}
  \prod_{q<q'}(2\cos k_q-2\cos k_{q'})^2 .
\label{eq:efpproduct}
\end{equation}
For the full set of $N$ modes the sine transform is orthogonal. The single-mode and pair contributions to the logarithm of Eq.~\eqref{eq:efpproduct} then cancel exactly.

For typical eigenstates the occupied modes are sampled uniformly across the band. At half filling, the probabilities of occupying a given mode and a given pair are $1/2$ and $(N-2)/[4(N-1)]$, respectively. The cancellation for the full set of modes and the identity $\prod_{q=1}^N\sin k_q=(N+1)/2^N$ give
\begin{equation}
-\overline{\ln p_0(\bm n^*)}=\frac{N\big[(N-2)\ln(N+1)+N\ln 2\big]}{4(N-1)}.
\label{eq:efpmean}
\end{equation}
The mean logarithmic EFP thus grows as $N\ln N/4$. We average the logarithm because the bound in Eq.~\eqref{eq:efpmagic} holds for each eigenstate. Averaging the probability first would give $-\ln\overline{p_0(\bm n^*)}=\ln\binom{N}{N/2}$ by completeness, which grows only linearly with $N$. By concavity of the square root,
\begin{equation}
 \overline m\le\frac{\pi}{N}\sqrt{\frac{-2\overline{\ln p_0(\bm n^*)}}{3g}}
 =O\!\left(\sqrt{\frac{\ln N}{gN}}\right).
 \label{eq:typicalrate}
\end{equation}
The same argument applied to Eq.~\eqref{eq:efpwidth} gives $\overline w=O(\sqrt{N\ln N})$ at fixed $g>0$. Thus the fraction of sites with appreciable fluctuations vanishes on average. Since $m\ge0$, Eq.~\eqref{eq:typicalrate} and Markov's inequality imply $m\to0$ in probability. This proves that typical eigenstates have subextensive magic. The approximate $N^{1/2}$ growth of $\overline M_1$ in Fig.~\ref{fig:static}~(c) is consistent with this bound, which leaves the asymptotic exponent undetermined. The limit $\overline{\Delta m}\to\ln2$ also requires the numerical extrapolation under PBC.

The ground state occupies the consecutive modes $q=1,\ldots,N/2$. The pair sum now samples only the lower half of the band and contributes at order $N^2$, whereas the single-mode term is $O(N\ln N)$. In the thermodynamic limit we find
\begin{equation}
 \lim_{N\to\infty}\frac{-\ln p_0(\bm n^*)}{N^2}
=\frac{2}{\pi^2}\sum_{r=1}^\infty\frac{\sin^2(r\pi/2)}{r^3}
=\frac{7\zeta(3)}{4\pi^2}.
\label{eq:efpgs}
\end{equation}
The pair sum divided by $N^2$ becomes the integral of $-\ln|2\cos x-2\cos y|$ over $[0,\pi/2]^2$ with measure $dx\,dy/\pi^2$. Its logarithmic singularities are integrable. Expanding the kernel as $2\sum_{r\ge1}\cos(rx)\cos(ry)/r$ gives Eq.~\eqref{eq:efpgs}.

The occupied orbitals thus determine how strongly the Hermitian state suppresses the configuration favored by the skin effect. For typical eigenstates, the $N\ln N$ growth of the mean logarithmic EFP is too slow to prevent nearly complete edge accumulation at fixed $g>0$. Both $\overline w/N$ and $\overline m$ must then vanish. In the ground state the logarithmic EFP grows on the same $N^2$ scale as the variation of $2gX$. Equations~\eqref{eq:efpwidth} and~\eqref{eq:efpmagic} therefore allow both $w$ and $M_1$ to be extensive. At moderate hopping asymmetry, the numerical results in Figs.~\ref{fig:static} and~\ref{fig:mech} support this linear growth with $N$.

\begin{figure}[t]
\includegraphics[width=\columnwidth]{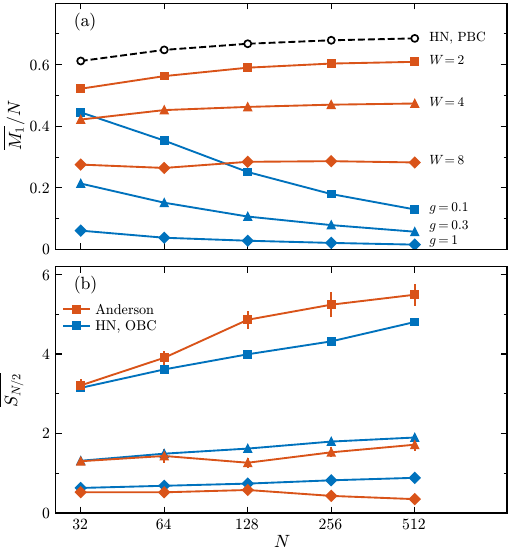}
\caption{Typical half-filled eigenstates of the Hermitian Anderson chain and the clean HN chain under OBC.
(a)~Mean magic density $\overline m$. The dashed line shows the clean chain with PBC for the qubits (antiperiodic fermions for these sizes).
(b)~Mean half-chain entanglement entropy $\overline{S_{N/2}}$.
The Anderson chain uses $J=1$, so the labels $W$ in (a) give $W/J$. Matching symbols compare the two chains at $(W/J,g)=(2,0.1)$, $(4,0.3)$, and $(8,1)$.
We sample one half-filled eigenstate uniformly for each of 16 disorder realizations in the Anderson chain and 8 to 768 eigenstates per point in the clean chain. Error bars show the standard error.}
\label{fig:anderson}
\end{figure}

\begin{figure*}[t]
\includegraphics[width=\textwidth]{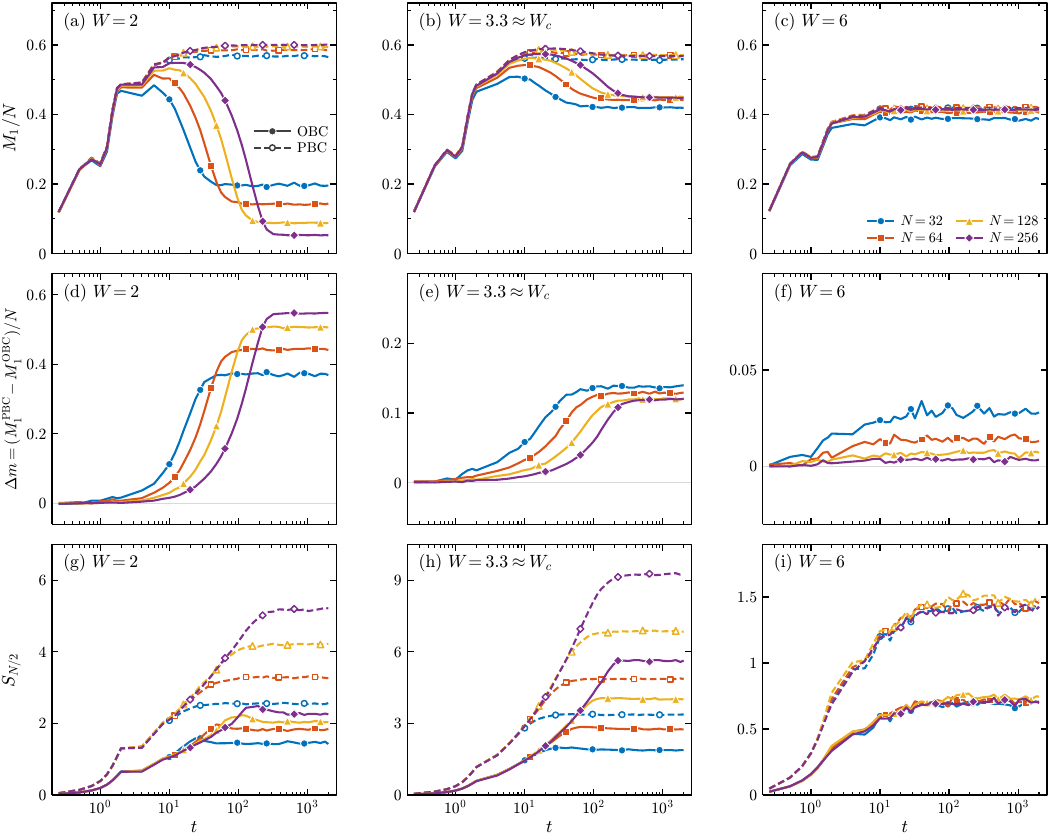}
\caption{Disorder-averaged dynamics after a N\'eel quench at $W=2$ (skin-effect phase), $3.3$ (near $W_c$), and $6$ (localized phase).
(a)--(c)~Magic density $M_1/N$ under OBC (solid lines, filled symbols) and PBC (dashed lines, open symbols). Symbols distinguish sizes at selected times.
(d)--(f)~Difference $\Delta m=(M_1^{\rm PBC}-M_1^{\rm OBC})/N$.
(g)--(i)~Half-chain von Neumann entropy $S_{N/2}$ of sites $1,\ldots,N/2$ under OBC (solid) and PBC (dashed).
At all 43 times we use the same disorder realizations under OBC and PBC. We use 128 realizations per size at $W=2$ and $6$. At $W=3.3$ we use 512 for each of $N=32,64,128$ and 256 for $N=256$.}
\label{fig:disdyn}
\end{figure*}

%=====================================================================
\section{Disordered Hatano-Nelson chain}\label{sec:dis}

\subsection{Edge accumulation and Anderson localization}\label{sec:disquench}

Edge accumulation and Anderson localization can both suppress entanglement between the two halves of the chain, yet their effects on magic can differ. In typical eigenstates of the clean open HN chain, almost all sites become nearly empty or nearly full as $N$ grows. The resulting suppression of on-site fluctuations forces $m\to0$ by Eq.~\eqref{eq:vbound}. In the Anderson chain, localized orbitals are centered throughout the bulk. A particle in a superposition of neighboring sites within one half can contribute to $w$ without entangling the two halves. Fluctuations throughout the bulk therefore allow extensive magic to coexist with area-law entanglement.

To separate these mechanisms, we compare typical half-filled eigenstates of the open Anderson chain ($g=0$) and the clean open HN chain ($W=0$) in Fig.~\ref{fig:anderson}. At $N=512$, the Anderson chain at $W/J=4$ and the clean HN chain at $g=0.3$ have comparable mean half-chain entanglement entropies of $1.7$ and $1.9$, respectively. Their mean magic densities differ by a factor of about eight ($0.47$ and $0.057$). At $W/J=8$ and $g=1$ the respective entropies are $0.35$ and $0.9$, with magic densities of $0.28$ and $0.02$. As $N$ increases, $\overline m$ approaches a finite value in the Anderson chain and decreases in the clean HN chain.

We next study the competition between these mechanisms after a N\'eel quench in the disordered HN chain. The factor $e^{g\hat X}$ in Eq.~\eqref{eq:quench_gauge} favors configurations in which particles have moved toward one edge. Anderson localization inhibits this motion under $H_0$, reducing the weight of these configurations in the Hermitian reference state. By increasing $W$ at fixed $g$, we test whether disorder can preserve bulk number fluctuations and sustain a finite magic density.
For this comparison, we set the left and right hopping amplitudes to $Je^{-g}=3/4$ and $Je^{g}=1/4$~\cite{Li2026}. Their sum and its inverse set the energy and time units, so $J=\sqrt{3}/4$, $g=-\tfrac12\ln 3$, and particles preferentially move to the left, giving $I>0$ for left-edge accumulation. The disorder widths $W/J=2$, $4$, and $8$ in Fig.~\ref{fig:anderson} correspond to $W=0.87$, $1.73$, and $3.46$ in these units. Following Refs.~\cite{Li2026,Gliozzi2025}, we refer to the regime of macroscopic particle accumulation at one edge as the skin-effect phase and to the strong-disorder regime as the Anderson-localized phase. This distinction concerns the many-body density after the quench. Single-particle skin modes can persist even as the particle-number imbalance decreases with size.

At weak disorder, the boundary conditions strongly affect the late-time magic density. At $W=2$, the initial growth of $m$ is similar under OBC and PBC. The drop in $m_{\rm OBC}$ at $t\approx0.4N$ accounts for the sharp rise in $\Delta m$ in Fig.~\ref{fig:disdyn}~(a)~and~(d). The initial transient largely subsides by $t\simeq2N$. From $N=32$ to $256$, the late-time value of $m_{\rm OBC}$ decreases by a factor of about four while $m_{\rm PBC}$ remains near $0.6$. Averaging over the last five times ($t=1024$ to $2000$) within each realization and then over disorder gives $\overline M_1=6.30(12)$, $9.15(19)$, $11.33(24)$, and $13.61(31)$ under OBC for successive doublings of $N$. The approximately constant increment per doubling is consistent with logarithmic scaling over this range, as observed for $S_{N/2}$~\cite{Li2026}.

At $W=6$, $m_{\rm OBC}$ approaches the periodic value near $0.41$ while $S_{N/2}$ obeys an area law, as seen in Fig.~\ref{fig:disdyn}~(c)~and~(i). Averaging $\Delta m$ in Fig.~\ref{fig:disdyn}~(f) over the same five times gives $0.0281(16)$ at $N=32$ and $0.00347(31)$ at $N=256$. At $W=3.3$, averaging $m_{\rm OBC}$ over these times in Fig.~\ref{fig:disdyn}~(b) gives $0.4500(25)$ at $N=128$ and $0.4480(32)$ at $N=256$. Across all four sizes $S_{N/2}$ in Fig.~\ref{fig:disdyn}~(h) grows approximately as $N^{1/2}$, consistent with Ref.~\cite{Li2026}. A common transition in entanglement and magic has also been reported in an all-to-all model~\cite{Dowarah2026}. In the HN chain, the half-chain entanglement entropy is subextensive on both sides of the transition, while the numerical results support extensive magic in the Anderson-localized phase.

\begin{figure*}[t]
\centering
\includegraphics[width=\textwidth]{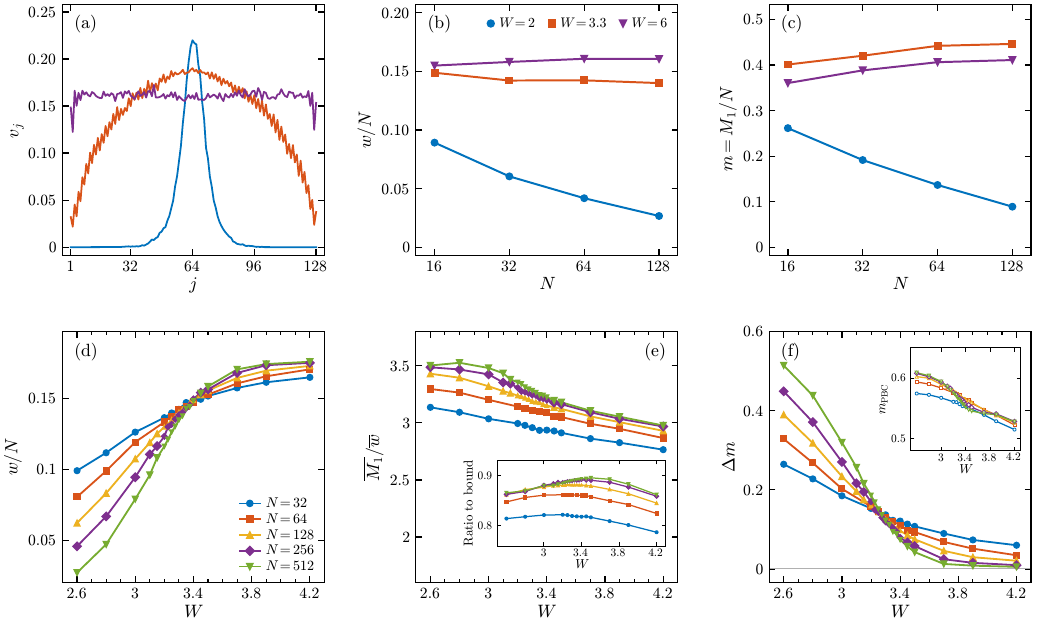}
\caption{On-site number variance and magic after the N\'eel quench at $t=2000$. We show disorder averages in (a)--(d) and (f) and ratios of averages in (e). Error bars give one standard error.
(a)--(c)~Open chains with 512 or 1024 realizations per point. Colors denote $W$ as in (b).
(a)~Site-resolved variance $v_j$ at $N=128$.
(b)~Mean variance per site $w/N$.
(c)~Magic density $m$ of the same states.
(d)--(f)~We use the 51\,776 realizations of Fig.~\ref{fig:disscaling}~(a)~and~(c). Symbols denote $N$ as in (d).
(d)~$w/N$ versus $W$.
(e)~$\overline{M_1}/\overline w$ and, in the inset, $\overline{M_1}/\overline{\sum_j h(2v_j)}$. We compute $w$ and the bound for each state before averaging.
(f)~Difference $\Delta m$ for open and periodic chains with identical on-site energies. The inset gives $m_{\rm PBC}$.}
\label{fig:dislate}
\end{figure*}

\subsection{On-site number variance and magic}\label{sec:probe}

The spatial distribution of on-site number fluctuations changes as edge accumulation weakens. We evaluate $v_j$ in each normalized state before averaging over disorder. If the occupation of a site is definite in every realization, then $\overline{v_j}=0$ even when $\overline{\rho_j}=1/2$. Computing the variance from the averaged density would include fluctuations between disorder realizations. At $N=128$ the variance in Fig.~\ref{fig:dislate}~(a) is appreciable only near the domain wall for $W=2$ but remains finite throughout the chain for $W=6$.

\begin{figure*}[t]
\centering
\includegraphics[width=0.768\textwidth]{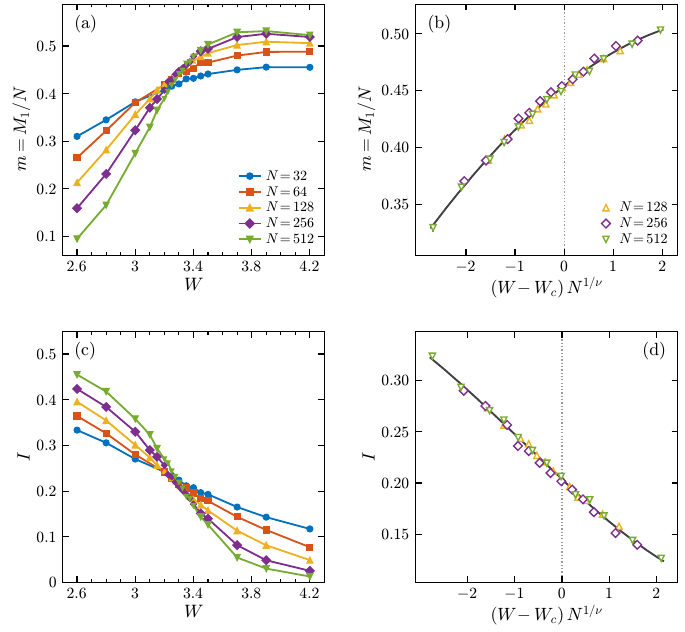}
\caption{Finite-size scaling after the N\'eel quench of the disordered open chain at $t=2000$.
(a) and~(c)~Disorder averages of the magic density $m=M_1/N$ and the particle-number imbalance $I=(N_L-N_R)/N$ between the two halves, with 64 to 1024 realizations per point.
(b) and~(d)~Scaling collapse for $N=128$, $256$, and $512$ using 24\,064 realizations at 13 values of $W$ from $3.10$ to $3.50$, with spacing $0.025$ from $3.20$ to $3.40$. We fit $m$ and $I$ separately using $x=(W-W_c)N^{1/\nu}$. Solid curves give the fits and dotted lines mark $x=0$. Error bars give one standard error.}
\label{fig:disscaling}
\end{figure*}

The spatially averaged variance $w/N$ and the magic density follow similar trends with $N$ in Fig.~\ref{fig:dislate}~(b)~and~(c). At $W=2$, increasing $N$ from 16 to 128 lowers the mean $w/N$ from $0.0893(8)$ to $0.0268(3)$ and the mean $m$ from $0.2616(21)$ to $0.0894(10)$. Over the same sizes at $W=6$, the mean $w/N$ increases from $0.1549(7)$ to $0.1605(4)$ and the mean $m$ from $0.3605(17)$ to $0.4109(10)$. If $\overline w/N$ vanishes as $N\to\infty$, Eq.~\eqref{eq:vbound} implies $\overline m\to0$. At strong disorder, a finite $\overline w/N$ is compatible with extensive magic. The evidence for this scaling comes from the direct estimates of $M_1$ on the same states.

As edge accumulation weakens, appreciable number fluctuations spread from the domain wall into the bulk. The rise of $\overline w/N$ with disorder becomes steeper in longer chains, and the curves for different sizes cross within a narrow interval of $W$, as seen in Fig.~\ref{fig:dislate}~(d). At $N=512$ and $W=3.325$, the mean magic reaches $89\%$ of the mean upper bound $\overline{\sum_j h(2v_j)}$, as shown in the inset of Fig.~\ref{fig:dislate}~(e). Beyond the crossing, $\overline{M_1}/\overline w$ decreases with increasing disorder. In the larger chains, the magic density reaches a broad maximum in Fig.~\ref{fig:disscaling}~(a) while $\overline w/N$ is still increasing.

\subsection{Scaling of magic and particle-number imbalance}\label{sec:locate}

To test whether the onset of extensive magic coincides with the weakening of edge accumulation, we compare the open-chain magic density $m=m_{\rm OBC}$ and the particle-number imbalance $I$ at $t=2000$ for the same disorder realizations. At weak disorder, longer chains exhibit a larger imbalance and a lower magic density. Both trends reverse at stronger disorder. The curves for different sizes cross near $W=3.3$ for both observables, as seen in Fig.~\ref{fig:disscaling}~(a)~and~(c).
We analyze the two observables separately using the finite-size scaling form~\cite{SlevinOhtsuki1999,PandaBanerjee2020}
\begin{equation}
 \overline Q(W,N)=F_Q(x),\qquad x=(W-W_c)N^{1/\nu},
 \label{eq:magicfss}
\end{equation}
where $Q$ denotes $m$ or $I$ and $\nu$ is the correlation-length exponent. For the three largest sizes, separate fits over $3.10\le W\le3.50$ give $W_c\simeq3.33$ and $\nu_{\rm eff}\simeq2.5$ for both observables, as shown in Fig.~\ref{fig:disscaling}~(b)~and~(d). The drift with size and time leaves the asymptotic exponent unresolved (Appendix~\ref{app:fss}).

At weak disorder, the late-time difference $\overline{\Delta m}$ grows with $N$ as edge accumulation suppresses the magic density in the open chain while the magic density on the ring remains finite. At strong disorder, Anderson localization inhibits transport to the edge and $\overline{\Delta m}$ tends to zero, as seen in Figs.~\ref{fig:disdyn} and~\ref{fig:dislate}~(f). For $N=256$ and $512$, the residual size dependence of $\overline m_{\rm PBC}$ shifts the crossing of $\overline{\Delta m}$ toward weaker disorder relative to that of $\overline m$ under OBC (Appendix~\ref{app:fss}). We therefore use $\overline{\Delta m}$ to quantify the sensitivity of magic to the boundary conditions and the open-chain magic density to locate the transition.
The resulting estimate of $W_c$ from $\overline m$ and $\overline I$ is consistent with the entanglement transition at $W=3.35\pm0.05$~\cite{Li2026}. It lies below the threshold $W_{\rm sp}\simeq3.56$ for single-particle localization at the band center~\cite{KawabataRyu2021,Li2026}. For the sizes and times studied, the onset of extensive magic thus tracks the weakening of edge accumulation. Occupations can fluctuate throughout the bulk even while single-particle skin modes persist.

\section{Conclusion and outlook}\label{sec:concl}

We find that the non-Hermitian skin effect can coexist with extensive ground-state magic and subextensive magic in typical eigenstates of the same clean open HN chain. Although all single-particle right eigenstates share the same exponential envelope, the occupied orbitals determine how far number fluctuations extend into the bulk. For any pure state of the site qubits, we show that the density profile alone bounds the magic density according to $m\le N^{-1}\sum_j h(2v_j)\le h(2w/N)$. When edge accumulation leaves almost every site nearly empty or nearly full, $w/N\to0$ and the magic density must vanish. Fluctuations on a finite fraction of sites are necessary but insufficient for extensive magic.

At half filling, the emptiness formation probability $p_0(\bm n^*)$ measures how strongly the Hermitian eigenstate suppresses the configuration with all particles in the favored half of the chain. The imaginary gauge transformation enhances the weight of this configuration relative to its mirror image by a factor $e^{|g|N^2/2}$. Weighting the on-site variances by distance from the midpoint yields an upper bound on $M_1$ proportional to $\sqrt{-\ln p_0(\bm n^*)}$ at fixed $g\ne0$. For typical eigenstates, the mean of $-\ln p_0(\bm n^*)$ grows only as $N\ln N$, too slowly to prevent nearly complete edge accumulation. We thus prove that $\overline{M_1}=O(\sqrt{N\ln N})$ and that $m$ vanishes in probability. In the ground state, the two effects compete on the same scale because $-\ln p_0(\bm n^*)$ grows as $N^2$. The bound then permits extensive magic, and our numerical results support a volume law at moderate hopping asymmetry.

After a N\'eel quench in the clean open chain, number fluctuations concentrate near the domain wall and the late-time total magic varies little with size. Disorder leaves the gauge factor unchanged, but Anderson localization inhibits transport to the edge. As edge accumulation weakens, number fluctuations spread into the bulk. We find numerical evidence for a transition to extensive magic in a regime where single-particle skin modes persist. The critical disorder strength inferred from the magic density agrees with estimates from the particle-number imbalance and half-chain entanglement entropy~\cite{Li2026}, although the asymptotic critical exponents remain unresolved. At strong disorder, localized orbitals support number fluctuations within each half of the chain, allowing extensive magic to coexist with area-law entanglement between the two halves.

Interactions diagonal in the occupation basis preserve both the gauge transformation~\eqref{eq:gauge} and the quench relation~\eqref{eq:quench_gauge}. An open question is whether interactions can sustain extensive magic by broadening the region of fluctuating occupations despite edge accumulation. For pure states, $M_2\le M_1$ by monotonicity of the R\'enyi entropy in its order. Equation~\eqref{eq:vbound} therefore implies the weaker bound $M_2\le\sum_j h(2v_j)$. Experiments could test this consequence by measuring $M_2$~\cite{Oliviero2022npj,HaugKim2023} and the density profile on identically prepared states conditioned on the absence of quantum jumps~\cite{Daley2014,Ashida2020}.

\begin{acknowledgments}
D.~C.~Liu thanks Masaki Oshikawa for his hospitality during the visiting in ISSP, The University of Tokyo. This work was supported by the Australian Research Council under Grant No.~DP240100838.
\end{acknowledgments}

\section*{Data availability}
All the data and code are available upon request.

\section*{AI Use Disclosure}
We used ChatGPT 6.3-Astra and Claude Fable 5.2 for assistance with scientific reasoning and interpretation. We asked these tools to help develop the analytical arguments and to suggest revisions to the manuscript.

%=====================================================================
\appendix

\section{Biorthogonal stabilizer R\'enyi entropies}\label{app:bio}

\begin{figure*}[t]
\centering
\includegraphics[width=\textwidth]{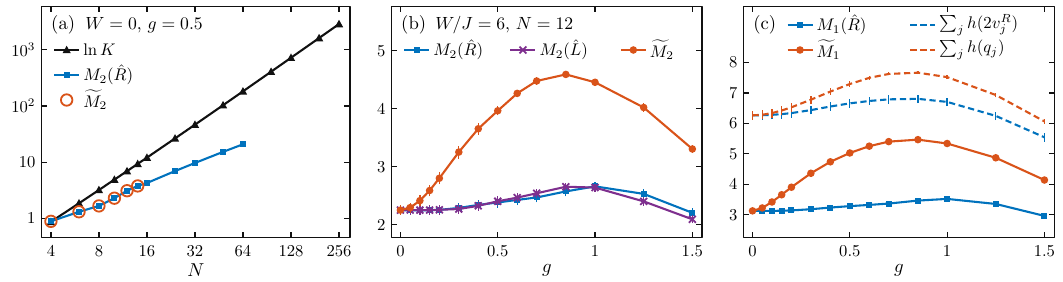}
\caption{Stabilizer R\'enyi entropies of half-filled ground states under OBC.
(a)~Clean chain at $g=0.5$. Black triangles show the logarithm of the Petermann factor $K$ up to $N=256$. Exact sums give $\widetilde M_2=M_2(\hat R)$ for $N\le14$. We use thermodynamic integration for $M_2(\hat R)$ at $16\le N\le64$ (Appendix~\ref{app:m2}).
(b)~$M_2(\hat R)$, $M_2(\hat L)$, and $\widetilde M_2$ versus $g$.
(c)~$M_1(\hat R)$ and $\widetilde M_1$ with bounds $\sum_j h(2v_j^R)$ and $\sum_j h(q_j)$, respectively (dashed lines).
In (b) and (c) we average exact sums and bounds over the same 48 realizations per $g$ at $W/J=6$ and $N=12$. Error bars give one standard error over Monte Carlo chains in (a) and disorder in (b) and (c).}
\label{fig:appbio}
\end{figure*}

We do not use the biorthogonal SRE to measure the magic of a single eigenstate. It depends on both eigenvectors and can be positive even when the right eigenstate is a stabilizer state. Under OBC the gauge factors cancel in $\langle L|\hat n_j|R\rangle$ because $[\hat X,\hat n_j]=0$. This cancellation need not hold for Pauli strings that change occupations.
To see how the two eigenvectors enter, set $\langle L|R\rangle=1$ and denote the unit vectors by $\ket{\hat R}$ and $\ket{\hat L}$. For $c_P=\langle L|P|R\rangle$, expanding $\ket R\bra L$ in Pauli strings gives $\sum_P c_P^2/d=1$ but $\sum_P |c_P|^2/d=K$, where $K=|\langle\hat L|\hat R\rangle|^{-2}$ is the Petermann factor. The weights $c_P^2/d$ can be negative or complex. Normalizing the squared moduli gives
\begin{equation}
 \widetilde\Xi_P=\frac{|c_P|^2}{dK}
 =\frac{|\langle\hat L|P|\hat R\rangle|^2}{d}.
 \label{eq:bio}
\end{equation}
Bell measurements give this distribution on $\ket{\hat R}\otimes\ket{\hat L}^{*}$~\cite{HaugKim2023,Montanaro2017}. Replacing $\Xi_P$ in Eq.~\eqref{eq:SRE} by $\widetilde\Xi_P$ defines the biorthogonal SRE $\widetilde M_n$. This entropy is invariant under a common Clifford unitary and additive under tensor products.

Since $\widetilde\Xi_P\le 1/d$, we have $0\le\widetilde M_n\le\ln d$. For finite $n>0$, $\widetilde M_n=0$ requires every nonzero weight to equal $1/d$. The identity string has weight $1/(dK)>0$, so $K=1$ and the states coincide up to a phase. Thus $\widetilde M_n$ vanishes precisely when both vectors represent the same stabilizer state. For any two nonorthogonal stabilizer states, all nonzero squared Pauli overlaps equal $1/K$~\cite{Aaronson2004}, giving $\widetilde M_n=\ln K$.

The OBC pair obtained from the same $\ket{\psi_0}$ in Eq.~\eqref{eq:gauge} obeys an additional constraint. The positive diagonal factors $e^{\pm g\hat X}$ preserve the support and phases of the occupation amplitudes. Since a stabilizer state has equal probabilities on its support~\cite{Aaronson2004}, the two normalized states must coincide if both are stabilizer states. In that case $K=1$ and $\widetilde M_n=0$.
The right eigenstate alone can nevertheless be a stabilizer state. In the two-site open HN chain at half filling, choose $g\ne0$ and $\varepsilon_2-\varepsilon_1=2J\sinh g$. The ground-state eigenvectors of Eq.~\eqref{eq:H} are $\ket{\hat R}=(\ket{10}+\ket{01})/\sqrt2$ and $\ket L\propto\ket{10}+e^{-2g}\ket{01}$. The Bell state has $M_n(\hat R)=0$, while the two eigenvectors are nonproportional and hence $\widetilde M_n>0$.

The flip probabilities reveal how both eigenvectors enter. For $s=R,L$, let $p_s(\bm n)=|\langle\bm n|\hat s\rangle|^2$, $\rho_j^s=\langle\hat s|\hat n_j|\hat s\rangle$, and $v_j^s=\rho_j^s(1-\rho_j^s)$. Summing over the phase indices $\bm b$ of the Pauli strings as in Sec.~\ref{sec:clean_mech} gives
\begin{equation}
 \sum_{\bm b}\widetilde\Xi_P
 =\sum_{\bm n}p_R(\bm n)\,p_L(\bm n\oplus\bm a).
 \label{eq:bioflip}
\end{equation}
Two independent configurations, one drawn from each state, differ at site $j$ with probability
\begin{equation}
 \begin{aligned}
 q_j&=\Pr\nolimits_{\tilde\Xi}(a_j=1)\\
    &=\rho_j^R(1-\rho_j^L)+\rho_j^L(1-\rho_j^R)\\
    &=v_j^R+v_j^L+(\rho_j^R-\rho_j^L)^2 .
 \end{aligned}
 \label{eq:bioq}
\end{equation}
In the Shannon limit $n\to1$, the chain rule in Eq.~\eqref{eq:bounds} and subadditivity give
\begin{equation}
 \widetilde M_1\le H_{\rm Sh}(\bm a)\le\sum_j h(q_j).
 \label{eq:biobound}
\end{equation}
For the right state alone, both configurations are drawn from $p_R$ and the flip probability is $2v_j^R$. When particles accumulate at opposite edges in the two states, a site can be nearly full in one state and nearly empty in the other. Then $q_j$ approaches unity and $h(q_j)$ tends to zero because the flip is nearly certain.

% Schedule the full-width figure for Appendix B on the next page.
\begin{figure*}[t]
\centering
\includegraphics[width=0.664\textwidth]{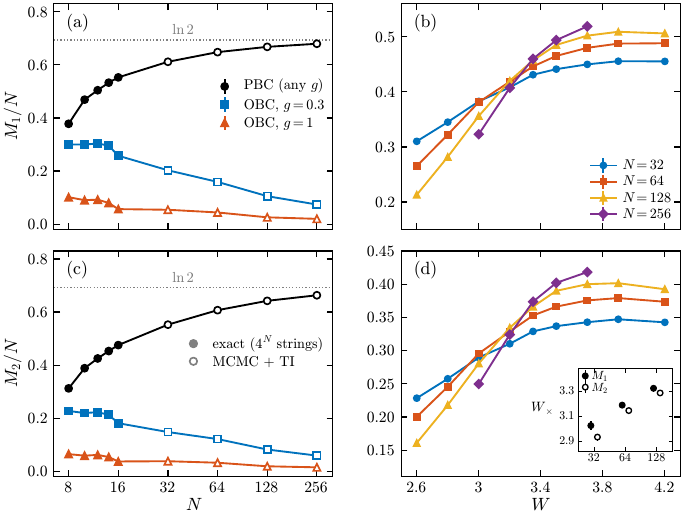}
\caption{Mean magic densities $M_1/N$ (top) and $M_2/N$ (bottom).
(a) and~(c)~Typical eigenstates of the clean chain with periodic spin boundary conditions (any $g$) and under OBC ($g=0.3$ and $1$). Dotted lines mark $\ln2$. Filled symbols give exact sums. Open symbols give the $\beta=1$ endpoint for $M_1$ and thermodynamic integration for $M_2$.
(b) and~(d)~Disordered open chain at $t=2000$ after a N\'eel quench. At each $(N,W)$, (b) uses all available realizations and (d) uses a subset with $M_1/N$ as a control variate. The subset sizes are $128$, $128$, $64$, and $16$ for $N=32$, $64$, $128$, and $256$, respectively. The inset in (d) gives the crossing $W_\times$ of each mean density for $N$ and $2N$ with paired bootstrap errors.}
\label{fig:appm2}
\end{figure*}

In the clean half-filled HN chain, particle--hole conjugation $\eta=\prod_j\sigma_j^x$ exchanges the hopping directions under either boundary condition. The Hamiltonian is then pseudo-Hermitian~\cite{Mostafazadeh2002}, with $H^\dagger=\eta H\eta$. For a nondegenerate real eigenvalue, $\ket{\hat L}\propto\eta\ket{\hat R}$. Hence $\rho_j^L=1-\rho_j^R$ and $q_j=1-2v_j^R$, so $h(q_j)=h(2v_j^R)$ and the two bounds coincide. In fact, multiplication by $\eta$ permutes the Pauli strings up to phases. The full distributions therefore agree up to relabeling, giving $\widetilde M_n=M_n(\hat R)=M_n(\hat L)$ for all $n>0$. This accounts for the equality of the two entropies in Fig.~\ref{fig:appbio}~(a).

The growth of $\ln K$ with $N$ in the same panel reflects the decreasing overlap of the normalized eigenvectors. Under OBC the similarity transformation $S=e^{g\hat X}$ factorizes over sites, so the biorthogonal reduced density matrix is similar to that of $\ket{\psi_0}$ and has the same entanglement spectrum~\cite{Chang2020}. The norms entering $K$, however, give $K=\langle e^{2g\hat X}\rangle_0\langle e^{-2g\hat X}\rangle_0$, where $\langle\cdot\rangle_0$ denotes the expectation in $\ket{\psi_0}$. At fixed $N$, $\ln K=4g^2{\rm Var}_0(\hat X)+O(g^4)$. The variance per particle gives the squared localization length of Resta and Sorella~\cite{RestaSorella1999}.

Random on-site potentials generally break the particle--hole symmetry. For $n=2$, the biorthogonal SRE is at least as large as the mean of the two individual SREs, even in the absence of this symmetry. Write $r_Q=\langle\hat R|Q|\hat R\rangle$ and $l_Q=\langle\hat L|Q|\hat L\rangle$. Expanding the two projectors in Pauli strings gives $d\widetilde\Xi_P=d^{-1}\sum_Q\chi(P,Q)r_Ql_Q$, with $PQP=\chi(P,Q)Q$. The single-site sign matrix divided by two is orthogonal, so its tensor product $\chi/d$ preserves the squared norm. Thus $\sum_P(d\widetilde\Xi_P)^2=\sum_Q r_Q^2l_Q^2$, and Cauchy--Schwarz gives
\begin{equation}
 \widetilde M_2\ge\frac{M_2(\hat R)+M_2(\hat L)}{2}.
 \label{eq:excess}
\end{equation}
Equality holds precisely when $r_Q^2=l_Q^2$ for all $Q$ because $r_{\mathbf{1}}=l_{\mathbf{1}}=1$. The biorthogonal entropy can still fall below the larger individual entropy.

In the disordered chain $\widetilde M_2$ first increases and then decreases with $g$ on average, as seen in Fig.~\ref{fig:appbio}~(b). In the same samples, $\widetilde M_1$ and its upper bound vary more strongly with $g$ than $M_1(\hat R)$ and its bound, as seen in Fig.~\ref{fig:appbio}~(c). The bound on $\widetilde M_1$ involves the difference between the two density profiles through Eq.~\eqref{eq:bioq}. The bound on $M_1(\hat R)$ depends only on the occupation fluctuations of the stationary right eigenstate.

\section{Scaling of \texorpdfstring{$M_2$}{M2} in the HN chain}\label{app:m2}

The bound on $M_1$ in Eq.~\eqref{eq:vbound} relies on the Shannon entropy of the Pauli distribution. We use $M_2=-\ln(d\sum_P\Xi_P^2)$ to test whether the boundary sensitivity and the disorder-driven change in scaling persist when Pauli strings with large expectation values carry greater weight. Under deterministic stabilizer protocols mapping pure states to pure states, $M_2$ cannot increase~\cite{LeoneBittel2024}, whereas $M_1$ can increase when measurements are allowed~\cite{HaugPiroli2023}.
Since the R\'enyi entropy is nonincreasing in its index,
\begin{equation}
 0\le \frac{M_2}{N}\le \frac{M_1}{N}
 \le \frac{1}{N}\sum_j h(2v_j).
 \label{eq:m2bound}
\end{equation}
Edge accumulation thus suppresses both magic densities when appreciable occupation fluctuations survive on a vanishing fraction of sites. For typical half-filled eigenstates of the clean open chain at fixed $g\ne0$, combining Eqs.~\eqref{eq:typicalrate} and~\eqref{eq:m2bound} gives $\overline{M_2}=O(\sqrt{N\ln N})$ and $M_2/N\to0$ in probability. A nonzero limiting value of $M_1/N$, however, leaves the scaling of $M_2$ undetermined.

\begin{figure*}[t]
\centering
\includegraphics[width=0.664\textwidth]{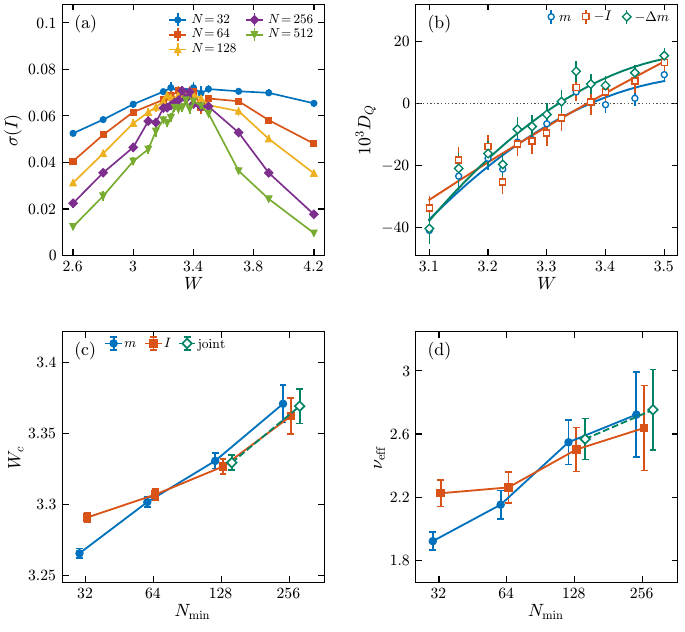}
\caption{Sample fluctuations, crossings, and finite-size scaling after the N\'eel quench at $t=2000$.
(a)~Sample standard deviation $\sigma(I)$ across $n_{\rm dis}$ disorder realizations, with approximate errors $\sigma(I)/\sqrt{2(n_{\rm dis}-1)}$.
(b)~$10^3D_Q$ for $Q=m,-I,-\Delta m$, where $D_Q=\overline Q_{512}-\overline Q_{256}$. The signs align the slopes. Curves are weighted quadratic fits. Error bars give one standard error.
(c) and~(d)~Critical disorder and effective exponent versus the minimum size retained, with $N_{\max}=512$. Circles and squares give separate fits for $m$ and $I$, respectively. Open diamonds give joint fits for $N_{\min}=128$ and $256$. Error bars give one bootstrap standard deviation. All fits in (b)--(d) use $3.10\le W\le3.50$.}
\label{fig:appfss}
\end{figure*}

We evaluate $M_2$ by exact summation for small systems and by thermodynamic integration for larger systems. Using the Majorana representation~\cite{Collura2024}, we sample Pauli strings with weights $\Xi_P^\beta$ by Metropolis updates~\cite{Tarabunga2023}. The mean of $-\ln(d\Xi_P)$ equals $M_1$ at $\beta=1$ and its integral from $\beta=1$ to $2$ gives $M_2$.
For typical eigenstates of the clean chain, both mean densities increase with $N$ on the ring and decrease at large $N$ under OBC, as seen in Fig.~\ref{fig:appm2}~(a)~and~(c). The data support extensive $M_2$ on the ring but leave the growth exponent under OBC unresolved. Here the spins are periodic on the ring, so the fermionic boundary condition depends on particle-number parity (Sec.~\ref{sec:hn}). In Fig.~\ref{fig:static} the fermions are periodic for every $N$.

After the N\'eel quench in the disordered open chain, both mean densities decrease with size at weak disorder and increase at stronger disorder, as seen in Fig.~\ref{fig:appm2}~(b)~and~(d). The direct averages of $M_2/N$ over the sampled subset already show this reversal without any correction from $M_1$. This supports the onset of extensive magic as disorder weakens edge accumulation and restores occupation fluctuations in the bulk.
The crossings of $M_2/N$ in the inset of Fig.~\ref{fig:appm2}~(d) drift toward $W_c\simeq3.33$ inferred from $M_1/N$. We use $M_1/N$ as a control variate to reduce the uncertainty in the mean $M_2/N$. These crossings support the change in scaling but do not independently determine $W_c$.

\section{Finite-size scaling and boundary sensitivity}\label{app:fss}

The peak in $\sigma(I)$ near $W=3.3$ narrows with increasing $N$, as seen in Fig.~\ref{fig:appfss}~(a). We expand the scaling functions in Eq.~\eqref{eq:magicfss} to cubic order~\cite{SlevinOhtsuki1999} and estimate statistical errors from 3000 bootstrap samples, keeping $m$ and $I$ paired at each $(N,W)$. For $N=128,256,512$, the fits in Fig.~\ref{fig:disscaling} give $W_c=3.331(5)$ and $\nu_{\rm eff}=2.55(14)$ for $m$, and $3.327(5)$ and $2.50(14)$ for $I$. A joint fit accounting for their covariance gives $W_c=3.329(5)$ and $\nu_{\rm eff}=2.57(13)$.

For $N=256$ and $512$, the fitted crossings in Fig.~\ref{fig:appfss}~(b) for $\overline m$ and $\overline I$ lie near $W=3.37$, while $\overline{\Delta m}$ crosses near $3.32$. With $D_Q=\overline Q_{512}-\overline Q_{256}$,
\begin{equation}
 D_{\Delta m}=D_{m_{\rm PBC}}-D_m .
 \label{eq:boundaryflow}
\end{equation}
Since $D_{m_{\rm PBC}}<0$ and $D_m$ increases with $W$ near its zero, $\overline{\Delta m}$ crosses at weaker disorder than $\overline m$.

We check numerical stability by halving the QR interval. At $N=256$ and $W=2$ in Fig.~\ref{fig:disdyn}, we exclude 22 of 150 pairs for which a projector entry changes by at least $10^{-3}$ at a sampled time $t\ge2$. Including them shifts the late-time mean $m$ by less than one standard error. We retain all realizations in the scaling analysis. At $N=512$ we repeat eight realizations at each of five disorder strengths from $3.2$ to $3.4$. Halving the QR interval changes the means of $m$ and $I$ at $t=2000$ by less than $4\times10^{-4}$ and $6\times10^{-5}$, respectively.

The estimates of $W_c$ and $\nu_{\rm eff}$ in Fig.~\ref{fig:appfss}~(c)~and~(d) drift with the minimum size retained. Omitting $N=128$ raises the joint estimate of $W_c$ to $3.369(12)$. A $1/N$ correction shifts the estimate from $m$ to $3.45$, but three sizes constrain this term poorly. Evolving the same 24\,064 realizations from $t=2000$ to $8000$ shifts the joint estimates by $\delta W_c=0.0030(8)$ and $\delta\nu_{\rm eff}=-0.100(23)$. We exclude $N=1024$ because the state still evolves appreciably at weak disorder.

% The references are embedded. No separate BibTeX notes file is used.
\makeatletter
\let\auto@bib@innerbib\@empty
\makeatother

\end{document}